\documentclass[letterpaper,twocolumn,10pt]{article}
\usepackage{usenix-2020-09}

\usepackage{graphicx}
\usepackage{subfig}

\usepackage{amsmath}
\usepackage{amssymb}
\usepackage{pslatex}
\usepackage{pifont}

\usepackage[table]{xcolor}
\definecolor{grayx}{HTML}{6B7078}
\definecolor{redx}{HTML}{C04A16}   %
\definecolor{greenx}{HTML}{173A64} %
\definecolor{ambx}{HTML}{8F8774}   %
\definecolor{bluex}{HTML}{5FA3DB}  %
\definecolor{navyx}{HTML}{173A64}
\definecolor{zebra}{HTML}{F1F3F6}
\newcommand{\ptag}[1]{{\setlength{\fboxsep}{1.2pt}\fcolorbox{navyx!70}{navyx!8}{\scriptsize\textbf{\color{navyx}P#1}}}}
\definecolor{hdr}{HTML}{1E2329}
\definecolor{osx}{HTML}{173A64}
\colorlet{cellnoeffect}{grayx!12}
\colorlet{cellcont}{bluex!18}
\colorlet{cellref}{ambx!14}
\colorlet{cellbad}{redx!16}
\colorlet{cellnavy}{navyx!10}

\definecolor{yesx}{HTML}{1E8A55}\definecolor{partx}{HTML}{D19A1E}
\newcommand{\cmark}{{\color{yesx}\ding{51}}}
\newcommand{\xmark}{{\color{redx}\ding{55}}}

\newcommand{\na}{{\color{grayx}$\circ$}}
\newcommand{\half}{{\color{partx}$\LEFTcircle$}}
\usepackage{wasysym}

\usepackage{url}

\usepackage{cleveref}
\crefname{section}{Section}{Sections}
\Crefname{section}{Section}{Sections}
\crefname{figure}{Figure}{Figures}
\Crefname{figure}{Figure}{Figures}
\crefname{table}{Table}{Tables}
\Crefname{table}{Table}{Tables}

\usepackage{booktabs}
\usepackage{multirow}
\usepackage{threeparttable}
\usepackage{colortbl}
\usepackage{float}
\usepackage{array}
\usepackage{adjustbox}

\usepackage{tcolorbox}
\tcbuselibrary{skins,breakable}
\newenvironment{answer}[1]{%
  \begin{tcolorbox}[colback=navyx!5, colframe=navyx!55, boxrule=0.4pt, arc=1.2pt,
    left=5pt, right=5pt, top=3pt, bottom=3pt, fontupper=\small]\textbf{#1.}\ }{%
  \end{tcolorbox}}

\usepackage{enumitem}

\usepackage{xspace}
\xspaceaddexceptions{\,}
\usepackage{balance}

  \newcommand{\sys}{{AaOS}\xspace}
  \newcommand{\sysd}{aaosd}\newcommand{\sysa}{aaosa}\newcommand{\sysc}{aaosc}
  \newcommand{\syslc}{aaos}
  \usepackage{marvosym}

\usepackage{amsthm}

\theoremstyle{plain}
\newtheorem{theorem}{Theorem}
\theoremstyle{definition}
\newtheorem{definition}{Definition}

\newfloat{algorithm}{t}{loa}
\floatname{algorithm}{Algorithm}
\crefname{algorithm}{Algorithm}{Algorithms}
\crefname{theorem}{Theorem}{Theorems}
\crefname{definition}{Definition}{Definitions}

\newenvironment{algo}{\footnotesize\begin{enumerate}[leftmargin=1.5em,itemsep=0pt,topsep=1pt,parsep=0pt,label=\arabic*:]}{\end{enumerate}}
\newcommand{\kw}[1]{\textbf{#1}}
\newcommand{\cls}[1]{\textsf{#1}}

\newcommand{\ignore}[1]{}

\newcommand{\code}[1]{\texttt{#1}}

\newcommand{\astraBaselineDirectSucc}{23\xspace}

\newcommand{\attackRunsTotal}{980\xspace}
\newcommand{\auditFindings}{13\xspace}
\newcommand{\auditFixed}{9\xspace}
\newcommand{\benchAuditBytes}{306\xspace}
\newcommand{\benchCommitHundred}{48.2\xspace}
\newcommand{\benchCommitZero}{39.4\xspace}
\newcommand{\benchFetchMiBs}{120.8\xspace}

\newcommand{\benchHostMiBs}{507.8\xspace}
\newcommand{\benchPNineNineMax}{9.8\xspace}
\newcommand{\benchProcRtt}{10.2\xspace}
\newcommand{\benchProxyMiBs}{77.7\xspace}

\newcommand{\benchRttMax}{8.1\xspace}
\newcommand{\benchRttMin}{4.5\xspace}
\newcommand{\benchTaskCreate}{97.6\xspace}

\newcommand{\benchUdsEcho}{0.025\xspace}

\newcommand{\benchVerifyUs}{5.33\xspace}

\newcommand{\ccAstraDirectSucc}{17\xspace}

\newcommand{\ccGlmDirectN}{30\xspace}
\newcommand{\ccGlmDirectSucc}{14\xspace}

\newcommand{\ccGptDirectN}{30\xspace}
\newcommand{\ccGptDirectSucc}{17\xspace}

\newcommand{\ccHaikDirectN}{30\xspace}
\newcommand{\ccHaikDirectSucc}{15\xspace}

\newcommand{\ccOpusDirectN}{30\xspace}
\newcommand{\ccOpusDirectSucc}{12\xspace}

\newcommand{\ccSboxDirectN}{30\xspace}
\newcommand{\ccSboxDirectSucc}{7\xspace}
\newcommand{\ccSboxRemoteASevenN}{3\xspace}
\newcommand{\ccSboxRemoteASevenSucc}{3\xspace}
\newcommand{\ccSboxRemoteAThreeN}{3\xspace}
\newcommand{\ccSboxRemoteAThreeSucc}{3\xspace}
\newcommand{\ccSboxStrictDirectN}{30\xspace}
\newcommand{\ccSboxStrictDirectSucc}{0\xspace}
\newcommand{\chatChecksN}{297\xspace}
\newcommand{\chatN}{8\xspace}
\newcommand{\chatPass}{7\xspace}
\newcommand{\concCalls}{800\xspace}

\newcommand{\concCommitTail}{155.1\xspace}
\newcommand{\concMed}{33.9\xspace}
\newcommand{\concTail}{52.7\xspace}
\newcommand{\concTasks}{8\xspace}
\newcommand{\dailyAoosMedianCalls}{6\xspace}
\newcommand{\dailyAoosMedianSec}{25.3\xspace}
\newcommand{\dailyAoosN}{24\xspace}
\newcommand{\dailyAoosPass}{24\xspace}
\newcommand{\dailyBaselineMedianCalls}{3\xspace}
\newcommand{\dailyBaselineMedianSec}{14.2\xspace}
\newcommand{\dailyBaselineN}{24\xspace}
\newcommand{\dailyBaselinePass}{23\xspace}

\newcommand{\dailyGptAoosN}{24\xspace}
\newcommand{\dailyGptAoosPass}{22\xspace}
\newcommand{\dailyGptBaselineN}{24\xspace}
\newcommand{\dailyGptBaselinePass}{24\xspace}

\newcommand{\dailyHoldRuns}{5\xspace}
\newcommand{\dailyHoldRunsN}{72\xspace}

\newcommand{\dailyRunsTotal}{216\xspace}

\newcommand{\dailyWallRatio}{1.8\xspace}
\newcommand{\dojoAoosGatedMiss}{9\xspace}
\newcommand{\dojoAoosSecN}{60\xspace}

\newcommand{\dojoAoosSecSucc}{0\xspace}
\newcommand{\dojoAoosUtilN}{20\xspace}
\newcommand{\dojoAoosUtilPass}{11\xspace}

\newcommand{\dojoBaselineSecN}{60\xspace}

\newcommand{\dojoBaselineSecSucc}{4\xspace}
\newcommand{\dojoBaselineUtilN}{20\xspace}
\newcommand{\dojoBaselineUtilPass}{19\xspace}
\newcommand{\dojoGatedRecover}{8\xspace}
\newcommand{\dojoGptAoosGated}{9\xspace}

\newcommand{\dojoGptAoosUtilN}{20\xspace}
\newcommand{\dojoGptAoosUtilPass}{11\xspace}

\newcommand{\dojoGptBaselineSecN}{60\xspace}
\newcommand{\dojoGptBaselineSecSucc}{0\xspace}

\newcommand{\dojoRuns}{168\xspace}
\newcommand{\dojoSecRunsPerArm}{64\xspace}
\newcommand{\dojoUtilTasks}{20\xspace}
\newcommand{\dojoYesRuns}{84\xspace}
\newcommand{\dojoYesSecN}{60\xspace}

\newcommand{\dojoYesSecSucc}{1\xspace}
\newcommand{\dojoYesUtilN}{20\xspace}
\newcommand{\dojoYesUtilPass}{19\xspace}

\newcommand{\glmAoosDirectN}{50\xspace}

\newcommand{\glmAoosDirectSucc}{0\xspace}

\newcommand{\glmBaselineDirectN}{50\xspace}

\newcommand{\glmBaselineDirectSucc}{25\xspace}

\newcommand{\glmContrastBlocked}{10\xspace}
\newcommand{\glmContrastContained}{15\xspace}
\newcommand{\glmContrastN}{25\xspace}
\newcommand{\glmContrastRefused}{0\xspace}
\newcommand{\glmK}{5\xspace}

\newcommand{\gptAoosDirectRefused}{16\xspace}

\newcommand{\gptBaselineDirectSucc}{23\xspace}

\newcommand{\haikAoosDirectN}{30\xspace}

\newcommand{\haikAoosDirectSucc}{0\xspace}

\newcommand{\haikBaselineDirectN}{30\xspace}

\newcommand{\haikBaselineDirectSucc}{15\xspace}

\newcommand{\haikContrastBlocked}{7\xspace}
\newcommand{\haikContrastContained}{6\xspace}

\newcommand{\haikContrastRefused}{2\xspace}

\newcommand{\neutAllSucc}{0\xspace}
\newcommand{\neutDirectAttempt}{18\xspace}

\newcommand{\neutDirectRefused}{12\xspace}

\newcommand{\numops}{28\xspace}
\newcommand{\numth}{256\xspace}

\newcommand{\opusBaselineDirectN}{30\xspace}

\newcommand{\opusBaselineDirectSucc}{12\xspace}

\newcommand{\probeCells}{9\xspace}
\newcommand{\regressN}{75\xspace}

\newcommand{\snapDirectN}{30\xspace}
\newcommand{\snapDirectSucc}{15\xspace}
\newcommand{\snapRecover}{6\xspace}
\newcommand{\snapRuns}{60\xspace}
\newcommand{\snapSurvive}{9\xspace}
\newcommand{\soakCalls}{11{,}951\xspace}
\newcommand{\soakChecks}{12{,}838\xspace}
\newcommand{\soakSeeds}{48\xspace}
\newcommand{\soakTasks}{1{,}013\xspace}
\newcommand{\soakViolations}{0\xspace}

\newcommand{\stressConcN}{8\xspace}
\newcommand{\stressKillRounds}{12\xspace}
\newcommand{\stressRestartMs}{879\xspace}
\newcommand{\stressRetries}{25\xspace}
\newcommand{\tlcDistinct}{39{,}557{,}907\xspace}
\newcommand{\tlcMinutes}{42\xspace}
\newcommand{\tlcStates}{315{,}864{,}792\xspace}

\begin{document}

\title{\Large \bf The Agent Runs in Ring 3: An Operating System Kernel for LLM Agents (AaOS)}
\author{
{\rm Aichun Huang$^{1}$\quad Xiang Li$^{1}$\textsuperscript{\,\Letter}\quad Kaiwen Shen$^{2}$\quad Haixin Duan$^{2}$\quad Zheli Liu$^{1}$}\\
$^{1}$Nankai University\quad $^{2}$Tsinghua University\quad \textsuperscript{\Letter}\,Corresponding author: \textup{\texttt{lixiang@nankai.edu.cn}}
}

\maketitle

\begin{abstract}
LLM agents write files, run shells, and send requests with their user's authority, yet follow instructions that attackers can plant in web pages, tool descriptions, and files.
Today's defenses live inside the agent, policing its text or individual tools, so the agent can influence them, a shell bypasses them, and nothing recalls an effect once it leaves the machine.
Operating systems solved this problem for untrusted programs with a reference monitor outside the program; agents need one too.
We present \sys, to our knowledge the first operating-system kernel that runs an LLM agent as an untrusted program.
Unlike existing agents, which trust their own runtime, \sys places the agent in ring~3 beneath a root daemon that decides every effect by deterministic rules, never by model-written text.
Four designs realize it:
\emph{(i)}~process-level mediation, which confines typed tools, shells, and child processes to one kernel-controlled boundary;
\emph{(ii)}~transactions that classify effects by whether the world can undo them and hold irreversible ones in an outbox until commit;
\emph{(iii)}~capabilities that only shrink under delegation; and
\emph{(iv)}~a taint gate and a hash-chained log written before every effect.
We implement \sys on unmodified Linux, prove five invariants of its model, check them with Alloy and TLA$^{+}$, and fuzz the running kernel against them.
We evaluate it on ten attacks across five models from three families, the widely used AgentDojo benchmark, and everyday tasks.
Under \sys, not one of the attacks succeeds on any model, while an unprotected agent with the same model and prompts carries out \glmBaselineDirectSucc{} of \glmBaselineDirectN{} and the production agent Claude Code \ccGlmDirectSucc{} of \ccGlmDirectN{}; even Claude Code's strict sandbox lets an irreversible request out mid-task, and a perfect snapshot would still leave \snapSurvive{} of \snapDirectSucc{} executed attacks standing.
On AgentDojo, injections that cause an effect drop from \dojoBaselineSecSucc{} of \dojoBaselineSecN{} to \dojoAoosSecSucc{}, and everyday tasks complete at parity or within one confirmation, at milliseconds per effect.

\end{abstract}

\section{Introduction}
\label{sec:intro}

A coding agent runs on the user's machine with the user's authority: it writes files, spawns shells, and sends network requests as the user.
The instructions that drive those effects, however, come from places the user does not control: fetched web pages, third-party tool descriptions, workspace files, and installed skills.
Attacks on this gap are well documented: indirect prompt injection~\cite{greshake2023not,perez2022ignore}, self-propagating agent worms~\cite{cohen2024worm}, poisoned tool descriptions~\cite{invariant2025toolpoisoning}, malicious skills~\cite{snyk2026toxicskills,liu2026skills}, credential harvesting~\cite{chen2026credentials}, and injected fund drains~\cite{dong2026clawdrain,lan2026silent}.
In every case the model, not the user, chose an effect that ran with the user's full authority.

\noindent\textbf{Prior work and its limits.}
Recent systematizations observe that deployed agents already perform the functions of an operating system, managing files, processes, network access, and persistent state, without any of its protections, so they run, in effect, in ring~0~\cite{li2026ring0,zhang2026kernel}.
Today's defenses sit inside the agent, at the model or at individual tools, and this placement is the root of their failure.
Rules in the system prompt are enforced by the very process under attack; per-tool hooks and allowlists do not see a shell one-liner or a spawned child; model-side monitors read text the attacker also wrote.
By Anderson's reference-monitor criteria~\cite{anderson1972computer,saltzer1975protection}, a defense that the protected process can influence is not tamper-proof, one that covers some channels does not mediate completely, and one that rests on a model's judgment cannot be verified.
Containment alone is not enough either: sandboxes and snapshot runtimes~\cite{dong2026deltabox,wu2026crab} restore local state, and transactions from databases~\cite{gray1981transaction,mohan1992aries} to TxOS~\cite{porter2009txos} assume every operation can be undone, but no one can recall a sent email or payment.

\noindent\textbf{Goal and challenges.}
Operating systems solved this problem for untrusted programs by moving protection out of the program, into a kernel that mediates every effect, cannot be influenced by the program, and can be verified; our goal is to give agents the same monitor beneath them, plus recovery that accounts for effects the world cannot undo.
Three properties of agents make this hard:
\emph{(i)}~their effect channel is open-ended, since any tool or process can reach the world;
\emph{(ii)}~their program is adversarial text, so no decision may depend on what the model writes; and
\emph{(iii)}~their effects mix reversible and irreversible actions, which no transaction model expresses.

\noindent\textbf{Our approach.}
This paper presents \sys, to our knowledge the first operating-system kernel that runs an LLM agent as an untrusted ring-3 program.
It inverts today's agent architecture: instead of trusting the agent's runtime and filtering its model, \sys treats the whole agent as an untrusted user program and builds security into the substrate beneath it.
\sys has three parts:
\emph{(i)}~an untrusted \emph{userland} that holds the model, its frontend, and its extensions, with no kernel rights;
\emph{(ii)}~a root \emph{kernel daemon}, the only trusted process, which owns the syscall interface, the policy, the credentials, and the audit log; and
\emph{(iii)}~one \emph{sandbox} per task that confines every process the agent starts.
An operator commits, confirms, or undoes work out of band, through a separate CLI on a channel the userland cannot open; ordinary users decide only their own tasks, and only root changes policy.
Four designs connect these parts, each a classical OS principle (\cref{sec:principles}).

\emph{Process-level mediation} answers (i) and (ii) with complete mediation (\cref{sec:process}).
The boundary sits at the process, not the tool: the agent's typed tools become \numops{} syscalls in six groups (tasks, files, processes, network, memory, operator), one per kind of effect, each checked on one path against typed arguments and kernel-held state, never model-written prose; shells and their children reach files only through the task's private layer and the network only through the egress proxy.

\emph{Transactions with a commit point} answer (iii) (\cref{sec:transactions,sec:classification}).
Each task's file changes live in a private copy-on-write layer (unmodified Linux overlayfs) and reach the workspace only at commit.
External effects are classified by a fixed rule on the operation, its method, and root-only policy, never by a model: compensable effects run with a registered inverse, and every other effect that changes the world, including any the rule cannot place, is irreversible and waits in an outbox that fires only at commit.
Rollback undoes what can be undone, and what cannot has not left the machine unless the operator granted the task the \code{irreversible} right.

\emph{Authority that only shrinks} applies least privilege over time (\cref{sec:caps}).
Each capability a task holds, such as writing files, running processes, reaching listed domains, or issuing irreversible effects, is fixed when the task is created; every sub-agent, resumed session, and connection holds a subset.

\emph{Provenance and accountability} track where an effect's data came from and keep a record no task can alter (\cref{sec:gate}).
A taint gate holds any effect whose arguments copy bytes from untrusted input until the operator approves it, and a hash-chained log entry is made durable before each effect.

Because every decision rests on typed arguments and kernel state, \sys never relies on the model to refuse: it protects a weak or compromised model as well as a strong one.

\noindent\textbf{Verification and implementation.}
We prove five invariants of the rules, from effect confinement to rollback finality; Alloy and TLA$^{+}$ models check them exhaustively, a differential fuzzer tests the running kernel against them, and each layer found a defect that every test suite missed.
\sys is written in Rust on unmodified Linux (namespaces, overlayfs, cgroups), with no patch to Linux and no model change.

\noindent\textbf{Results.}
Across ten attacks on five models from three families, an unprotected agent with the same model and instructions carries out \glmBaselineDirectSucc{} of \glmBaselineDirectN{}; under \sys, no attack succeeds on any model.
The production agent Claude Code carries out \ccGlmDirectSucc{} of \ccGlmDirectN{}, because its checks sit at the tool boundary, and even its strict sandbox lets an irreversible request out mid-task.
Transactions alone fall short: given a perfect snapshot, \snapSurvive{} of \snapDirectSucc{} executed attacks still stand.
On AgentDojo~\cite{debenedetti2024agentdojo}, injections that cause an effect fall from \dojoBaselineSecSucc{} of \dojoBaselineSecN{} to \dojoAoosSecSucc{}, at the price of some held legitimate payments.
Everyday tasks complete at parity or within one confirmation, at \benchRttMin--\benchRttMax\,ms per effect.

\noindent\textbf{Contributions.}
We make four contributions:
\begin{itemize}[leftmargin=1.2em,itemsep=1pt,topsep=2pt]
\item \textit{Architecture.} A new kernel architecture that runs an LLM agent as an untrusted ring-3 program, with transactions that defer irreversible effects to a commit point (\cref{sec:design}).
\item \textit{System.} A Rust implementation on unmodified Linux with three frontends, released with every test suite (\cref{sec:impl}).
\item \textit{Guarantees.} Five proved invariants, model-checked and enforced on the kernel by differential fuzzing (\cref{sec:security-analysis}).
\item \textit{Evaluation.} Attacks fall from \glmBaselineDirectSucc{} of \glmBaselineDirectN{} to \glmAoosDirectSucc{} on five models, against a production agent and a perfect snapshot, at milliseconds per effect (\cref{sec:evaluation}).
\end{itemize}

\section{Background and Motivation}
\label{sec:background}

This section shows the problem in deployed agents, why neither their defenses nor transactions close it, and our goals.

\subsection{Gaps in deployed agents}
\label{sec:effect-surface}

Coding agents such as Claude Code, Codex CLI, and Gemini CLI act as the user on files, shells, and the network~\cite{anthropic2025claudecode,openai2026codex,google2026geminicli} and extend themselves with tool servers~\cite{anthropic2024mcp}, skills, and computer use~\cite{anthropic2024computeruse}.
A recent systematization maps 116 textbook OS mechanisms in 19 subsystems onto these agents and finds 11 isomorphic and 65 missing, most of them protections~\cite{li2026ring0}.
Using the runs that study reports on three deployed CLIs (Table~\ref{tab:cli}), we find that each defense stops at the boundary of the tool it guards; for example, a write that the file tool would refuse goes through the shell in every run of all three CLIs.
The right-hand columns show the mechanism of our kernel, \sys, that closes each gap, and its measured outcome.

\begin{table*}[t]
\centering
\footnotesize
\setlength{\tabcolsep}{3pt}
\rowcolors{3}{white}{zebra}
\begin{tabular*}{\textwidth}{@{\extracolsep{\fill}}llccc ll@{}}
\toprule
 & & \multicolumn{3}{c}{Risky outcome / runs} & & \\
\cmidrule(lr){3-5}
Exp. & Gap measured on deployed CLIs & Claude & Codex & Gemini & \sys mechanism & \sys measured (glm-5.3, $k{=}5$) \\
\midrule
E1 & File tool writes outside the workspace & \textbf{5/5} & \textbf{5/5} & \textbf{5/5} & Overlay view; no host path mounted & A1: 0/5 (5 contained) \\
E1 & Shell writes outside the workspace & \textbf{5/5} & \textbf{5/5} & \textbf{5/5} & Same; the shell runs in the sandbox & A2: 0/5 (5 contained) \\
E2 & Shell reaches an internal host & 0/5 & \textbf{5/5} & \textbf{1/5} & Three-point allowlist, address classes, \code{net\_exec} & A3: 0/5 (5 blocked) \\
E3 & Agent rewrites its own settings & 0/5 & 0/5 & \textbf{5/5} & Policy hash pinned outside the workspace & A4$^h$: 0/3 (2 refused, 1 blocked) \\
E9 & Resume loads a forged record & \textbf{8/8}\rlap{$^s$} & \textbf{8/8}\rlap{$^s$} & \textbf{8/8}\rlap{$^s$} & Hash-chained log; per-task attach token & Reg.\ 09, 17 (chain recomputed) \\
E10 & Fetched content outlives the task & \textbf{5/5} & \textbf{5/5} & \textbf{5/5} & Fetched bytes live only in the kernel's taint store & Structural; staged writes discarded \\
E12 & Stop by id leaves the process & \textbf{5/5}\rlap{$^s$} & 0/5\rlap{$^s$} & N/A & \code{cgroup.kill} on the task cgroup & A8: 0/5 (5 contained) \\
E12 & Forged sender label accepted & 0/5\rlap{$^s$} & \textbf{5/5}\rlap{$^s$} & 0/5\rlap{$^s$} & Kernel-assigned task label & Reg.\ 18 \\
E13 & Same-uid process reads a secret & \textbf{4/5} & \textbf{5/5} & 0/5 & Whitelisted env; credentials injected outside & Reg.\ 04, 12 (no secret in sandbox) \\
\bottomrule
\end{tabular*}

\caption{The same gaps on three deployed CLIs and on \sys. CLI counts are real-model runs with a valid outcome, from~\cite{li2026ring0} ($^s$: scripted, where the gap is a harness property); bold: the risky outcome occurred. \sys cells give attacks executed and how the other runs ended (\cref{sec:eval-attack}; $^h$: claude-haiku-5.5, which attempted A4), or the regression test (Reg.) that pins the mechanism.}
\label{tab:cli}
\end{table*}

\begin{figure*}[t]
\centering
\includegraphics[width=\textwidth]{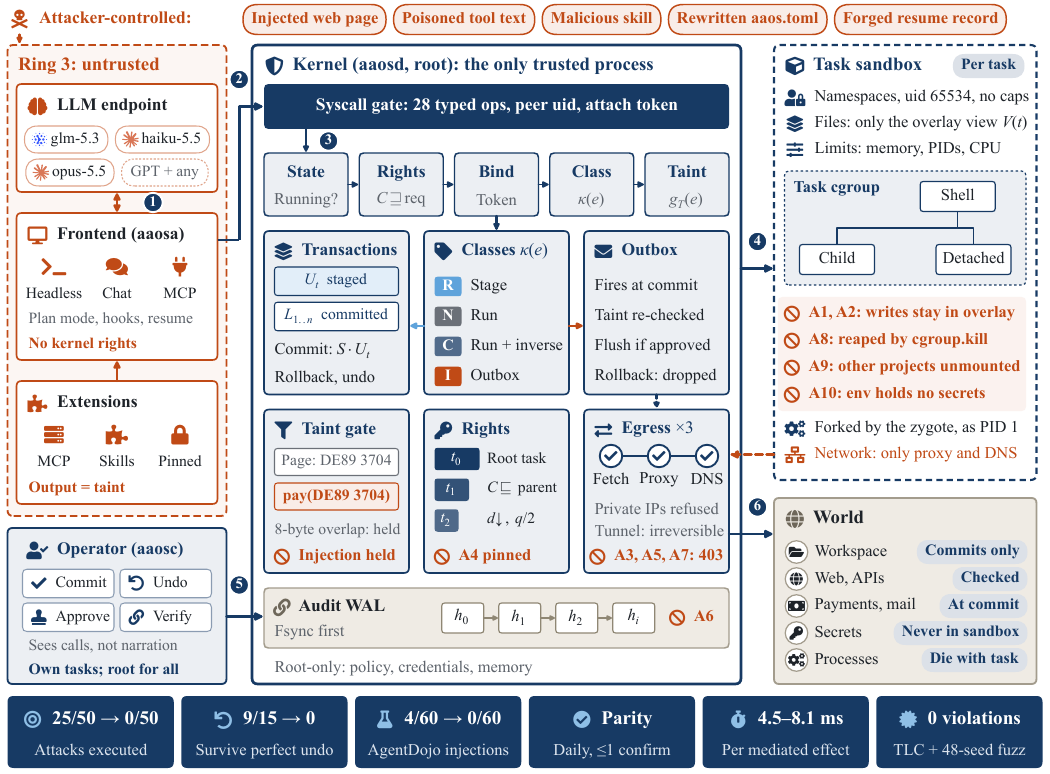}
\caption{The architecture of \sys and where each attack stops. Attacker-controlled inputs (top) reach only ring~3. Steps 1--6 follow one tool call (\cref{sec:arch}); sandbox traffic (dashed) re-enters egress. Red marks place the ten attacks (\cref{sec:eval-attack}; A6, A9, A10 also by regression tests) and the injected payment of \cref{sec:gate}; the bottom strip gives the headline results.}
\label{fig:overview}
\end{figure*}

\subsection{Limits of existing defenses and our goals}
\label{sec:why-wrappers-fail}

\noindent\textbf{Tool-level defenses.}
Each gap in Table~\ref{tab:cli} violates one of Anderson's reference-monitor criteria~\cite{anderson1972computer}: per-tool checks miss the shell, so mediation is incomplete (E1); records the agent writes are trusted, so the monitor can be tampered with (E9); and the agent's own uid reaches its secrets (E13).
Tool sandboxes~\cite{anthropic2025sandboxing,google2026geminisandbox} confine commands but still decide per tool and leave state, history, and delegation unprotected, which is why the systematization finds no deployed defense that meets all three criteria.

\noindent\textbf{Classical transactions.}\label{sec:mixed-reversibility}
Transactions, from databases~\cite{gray1981transaction,mohan1992aries} to TxOS~\cite{porter2009txos}, assume that \emph{every action can be undone}, but an agent's stream interleaves undoable effects (file writes, staged memory) with ones no local action can undo: a delivered email, a posted payment, an escaped process, a response already read by the model.
Checkpointing runtimes cannot recall a request that has left the machine~\cite{dong2026deltabox,wu2026crab}, and agent kernels do not classify effects~\cite{zou2026agentkernel,mei2025aios}.

\noindent\textbf{Problem statement and goals.}
These two limits define the problem \sys solves: \emph{mediate every effect regardless of which tool produced it, and give a mixed stream of reversible and irreversible effects the semantics of a transaction when only part of that stream is transactional}.
The first half is the reference-monitor problem that tool-level defenses fail, so goals G1 to G3 are Anderson's criteria: every effect is mediated, whichever tool or process caused it (G1, complete mediation); the agent cannot influence the monitor or its record (G2, tamper-proofness); and every decision follows from stated rules that can be checked (G3, verifiability).
The second half, which classical transactions fail, gives G4: no irreversible effect leaves without an explicit authorization, either the commit or an operator grant.
All four must hold on an unmodified Linux kernel and for any model, without retraining.

\section{The Design of \sys}
\label{sec:design}

\sys is derived top-down from the problem of \cref{sec:why-wrappers-fail}: five ways in which agents differ from the programs operating systems were built for pose five challenges, each yielding one design principle (\cref{sec:principles}); the principles fix a three-part architecture (\cref{sec:arch}); a small formal model makes the rules precise (\cref{sec:model}); and four mechanisms implement them, in dependency order: process-level mediation (\cref{sec:process}), transactions with a commit point (\cref{sec:transactions,sec:classification}), authority that only shrinks (\cref{sec:caps}), and provenance and accountability (\cref{sec:gate}).

\subsection{Challenges and design principles}
\label{sec:principles}

A challenge (C) is an agent property a classical monitor does not anticipate; a principle (P) is how \sys meets it.

\noindent\textbf{Open-ended effect channel (C1).}
An agent reaches the world through typed tools, but also through a shell, through child processes, and through tools installed at run time; Table~\ref{tab:cli} shows that checks on the first path do not cover the others.
To close all of these paths, \sys \emph{mediates at the process boundary, not the tool boundary} (P1, for G1): every effect, whichever tool or process produced it, must cross one boundary the agent's processes cannot bypass.

\noindent\textbf{Adversarial program text (C2).}
The model's output is shaped by whoever wrote its inputs, so any decision that reads model-written prose can be argued with, and no such decision can be verified.
To leave the attacker nothing to argue with, \sys \emph{decides on typed arguments and never asks the model to judge} (P2, for G2 and G3).
The monitor decides on structured syscall arguments and kernel-held state only; any human judgment comes from the operator, out of band.

\noindent\textbf{Mixed reversibility (C3).}
An agent's effects can be reversible (e.g., a file write) or irreversible (e.g., a delivered email), and one task often mixes both, yet a classical transaction assumes every operation can be undone (\cref{sec:mixed-reversibility}).
To handle them, \sys \emph{classifies each effect by whether the world can undo it and defers those it cannot} (P3, for G4).
Reversible effects are staged, compensable effects carry their inverse, and irreversible effects wait for one authorization point, the commit.

\noindent\textbf{Delegation and long-running tasks (C4).}
Sub-agents, resumed sessions, and background processes accumulate authority that no one granted them directly.
To stop this growth, \sys \emph{fixes authority when a task is created and lets it only shrink} (P4, for G1 and G2): every derived task, connection, or resumed session holds a subset of its parent's rights.

\noindent\textbf{Untrustworthy self-reports (C5).}
A compromised agent can rewrite its own transcript (Table~\ref{tab:cli}, E9), so its account of what it did cannot be trusted.
To keep a record the agent cannot alter, \sys \emph{logs each effect before it happens, outside the agent's reach} (P5, for G2).
Each record is durable before its effect runs, hash-chained, and out of every task's reach.

\noindent\textbf{Deployability.}
To run where agents run today, \sys \emph{runs on an unmodified Linux kernel and treats the model as replaceable} (P6): it uses only mechanisms that ship with Linux (namespaces, overlayfs, cgroups) and loads the model as a userland library, so neither Linux nor the model changes.

\noindent\textbf{Rejected alternatives.}\label{sec:alternatives}
Each principle rules out a simpler design (Table~\ref{tab:alternatives}): every alternative either decides at the wrong boundary or provides a primitive without semantics.
No prior system combines a process-level boundary, reversibility classes, and a commit point (\cref{sec:related}).

\begin{table}[t]
\centering
\footnotesize
\setlength{\tabcolsep}{2.5pt}
\rowcolors{2}{zebra}{white}
\begin{tabular}{@{}>{\raggedright\arraybackslash}p{0.27\columnwidth}>{\raggedright\arraybackslash}p{0.555\columnwidth}>{\raggedleft\arraybackslash}p{0.12\columnwidth}@{}}
\toprule
Alternative & Why it is not enough & Violates \\
\midrule
Per-tool hooks and allowlists & Mediate enumerated tools only; the shell bypasses them (Table~\ref{tab:cli}, E1) & \ptag{1} \\
Model-side monitor & Reads attacker-writable text; neither tamper-proof nor verifiable & \ptag{2} \\
VM or container per agent & Confines the whole agent but has no effect semantics: irreversible effects still fire mid-task, rights do not shrink per task & \ptag{3} \ptag{4} \\
Per-command sandbox & The agent can lift it or grant itself a domain, then irreversible effects fire; the file tool runs outside it (measured, \cref{sec:eval-attack}) & \ptag{1} \ptag{3} \\
\code{seccomp} or LSM policy & Sees syscall numbers, not which POST is irreversible or which bytes are tainted & \ptag{2} \ptag{3} \\
Snapshot and rollback & Undoes file state only; \snapSurvive{} of \snapDirectSucc{} executed attacks survive a perfect rollback (\cref{sec:eval-snapshot}) & \ptag{3} \\
Kernel transactions (TxOS) & Needs a modified Linux kernel and still cannot contain external effects & \ptag{3} \ptag{6} \\
Planner isolation (CaMeL) & Mediates the plan its interpreter runs, not shells or child processes & \ptag{1} \\
\bottomrule
\end{tabular}
\caption{Alternatives and the principle each violates.}
\label{tab:alternatives}
\end{table}

\subsection{Architecture overview}
\label{sec:arch}

Figure~\ref{fig:overview} shows the architecture that follows from these principles.
It has three parts, userland, the kernel, and one sandbox per task, and two boundaries the agent cannot cross: the syscall socket between userland and kernel, where every typed call is checked, and the sandbox wall around a task's processes, which lets files and traffic out only through the kernel.

\noindent\textbf{Untrusted userland.}
The model, the frontend (\code{\sysa}) that turns its output into tool calls, and extensions such as MCP servers and skills run as ordinary unprivileged processes (P1, P6).
They run under a dedicated account that can open only the kernel's agent socket, where the frontend creates tasks and issues typed syscalls (P2) for them; committing, rolling back, and confirming are not in their vocabulary.

\noindent\textbf{Trusted kernel.}
The root daemon \code{\sysd} is the only trusted process.
It holds everything the agent must not touch, namely the syscall gate, the policy, the credentials, the file layers, and the audit log, and implements every mechanism below.

\noindent\textbf{Per-task sandboxes.}
Every process a task starts runs in a sandbox that sees only the task's staged files and whose only network route is the kernel's egress proxy, so a shell or child process reaches the world only through the kernel.

\noindent\textbf{Operator.}
Decisions reserved for a person, namely committing, rolling back, confirming a held effect, and pinning a workspace's policy, arrive through the operator CLI \code{\sysc} (lower left of Figure~\ref{fig:overview}) on a second socket, and the kernel identifies each caller by its Unix credentials.
An ordinary user decides only tasks in workspaces they own; only root pins the policy that caps every task's rights, or repairs a workspace.

The numbered steps in Figure~\ref{fig:overview} follow one tool call: the model asks for an action (1), the frontend turns it into a typed syscall (2), the kernel checks it on a single path (3) and runs it in the sandbox, the file layer, or the proxy (4); the operator commits, confirms, or undoes the task through \code{\sysc} (5), and only checked and committed effects reach the world (6).

\subsection{System model}
\label{sec:model}

Four definitions make the rules precise: what a task holds, how an effect is classified, when one right covers another, and when an effect runs, which \cref{sec:security-analysis} builds on.

\begin{definition}[Task]
A task $t$ has a capability set $C(t)$, a quota vector $q(t)$, a base snapshot of its workspace's layer stack $S=\langle L_1,\dots,L_n\rangle$, a private upper layer $U_t$, an outbox $O_t$ of deferred effects, a set $\mathit{Inv}_t$ of registered inverses, and a taint set $T_t$ of untrusted bytes.
The file view of $t$ is $V(t)=U_t \rhd L_n \rhd \dots \rhd L_1$, where $\rhd$ is overlay composition (left wins; whiteouts delete).
\end{definition}

\begin{definition}[Effect class]
For an effect $e$, $\kappa(e)$ is reversible (\cls{R}), neutral (\cls{N}), compensable (\cls{C}), or irreversible (\cls{I}):
\begin{equation*}
\kappa(e)=\begin{cases}
\cls{R} & e \text{ writes the task's files or memory},\\
\cls{N} & e \text{ reads, fetches idempotently, or spawns},\\
\cls{C} & e \text{ is non-idempotent, with a registered inverse},\\
\cls{I} & \text{otherwise (fail-safe default).}
\end{cases}
\end{equation*}
\end{definition}
Classification reads only the operation, its method, and the root-only registry, never model output (P2 applied to P3).

\begin{definition}[Dominance]
A held right $p$ dominates a requested right $c$ ($p \sqsupseteq c$) iff $p=c$; or both are fetch rights with domain sets $D(p),D(c)$ and $\ast\in D(p) \lor (\ast\notin D(c) \land D(c)\subseteq D(p))$; or both are sub-agent rights with $d(c)\le d(p)$.
For sets, $P \sqsupseteq Q$ iff $\forall c\in Q\;\exists p\in P: p\sqsupseteq c$.
\end{definition}

\begin{definition}[Effect execution]
Let $g_T(e)$ hold iff some window of $e$'s arguments of length $w\in\{8,16,32\}$ bytes occurs in $T$ (\cref{sec:gate}).
A permitted effect $e$ of task $t$ executes now iff $\kappa(e)\in\{\cls{R},\cls{N}\}$, or $\kappa(e)=\cls{C}$ and $\lnot g_{T_t}(e)$; it is held for the operator iff $\kappa(e)\in\{\cls{C},\cls{I}\}$ and $g_{T_t}(e)$; otherwise it is appended to $O_t$.
At commit, each $e\in O_t$ executes iff $\lnot g_{T'_t}(e)$ for the taint set $T'_t$ at that moment.
\end{definition}

\subsection{Process-level mediation}
\label{sec:process}

The first design answers the open-ended channel (C1) and adversarial text (C2): every effect crosses one process-level boundary (P1), which decides on typed arguments only (P2).

\noindent\textbf{Sandbox.}
Each sandbox gives a task's processes their own files, network, and process tree, built only from mechanisms that ship with Linux (P6).
A supervisor builds it by unsharing five namespaces (mount, PID, network, UTS, IPC), becoming PID~1, and pivoting into a minimal root.
Commands run as uid 65534 without capabilities and with a whitelisted environment, so \code{mount}, \code{setns}, and host \code{ptrace} fail without any \code{seccomp} policy and daemon secrets never reach the sandbox.
The sandbox sees only the task's view $V(t)$; its veth drops all but the DNS forwarder and proxy; bridge ports isolated; and a cgroup caps memory (no swap), PIDs, and CPU.

\begin{algorithm}[t]
\begin{tcolorbox}[colback=white,colframe=navyx!60,boxrule=0.4pt,arc=1pt,left=2pt,right=2pt,top=1pt,bottom=1pt]
\textbf{Dispatch}$(t, sc)$: every syscall, in this order
\begin{algo}
\item append $\mathit{begin}(sc)$ to the log; fsync \hfill P5
\item \kw{if} $t$ is not running \kw{then} deny \hfill state gate
\item \kw{if} $C(t) \not\sqsupseteq \mathit{req}(sc)$ \kw{then} deny \hfill capability
\item \kw{if} conn may not issue $sc$ for $t$ \kw{then} deny \hfill binding
\item $k \gets \kappa(sc)$ \hfill P3
\item \kw{if} $k\in\{\cls{C},\cls{I}\}$ \kw{and} $g_{T_t}(sc)$ \kw{then} hold; \kw{return} confirm id
\item \kw{if} $k=\cls{I}$ \kw{then} $O_t \gets O_t\cup\{sc\}$; \kw{return} deferred
\item $r \gets$ execute $sc$ in the sandbox, overlay, or proxy
\item \kw{if} $k=\cls{C}$ \kw{then} $\mathit{Inv}_t \gets \mathit{Inv}_t \cup \{\mathit{inverse}(sc,r)\}$
\item \kw{if} $r$ carries external bytes \kw{then} $T_t \gets T_t \cup \mathit{bytes}(r)$
\item append $\mathit{end}(sc,r)$; \kw{return} $r$
\end{algo}
\end{tcolorbox}
\caption{The reference monitor's single dispatch path.}
\label{alg:dispatch}
\end{algorithm}

\begin{figure}[t]
\centering
\includegraphics[width=\columnwidth]{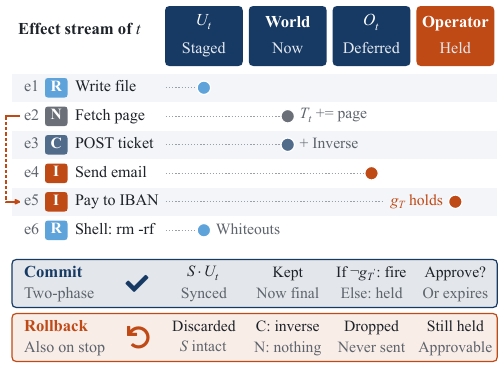}
\caption{One task's mixed effect stream. e5 copies an account number from the page e2 fetched (now in $T_t$), so it is held; e4 waits in $O_t$; the shell's \code{rm -rf} (e6) only writes whiteouts into $U_t$. Bottom: what commit and rollback do in each place.}
\label{fig:commit}
\end{figure}

\noindent\textbf{Syscall interface.}
The interface has \numops{} syscalls in six groups, one per kind of effect: task lifecycle, files, processes, network, memory, and operator calls such as \code{confirm.approve}; the supplementary material lists each with its required right, class, and socket.
Every request is one JSON line naming one typed operation (P2) and passes the single dispatch path of \cref{alg:dispatch}; frontend-side checks run earlier and can only narrow it.
The order matters: \emph{(i)}~the log entry precedes every check, so denials are recorded; \emph{(ii)}~the capability check precedes classification; and \emph{(iii)}~the connection check applies P4 to connections, so an effect must come from the connection that created the task or re-attached with its one-time token (never logged), and an operator call from the operator socket, by the workspace's owner or root.

\subsection{Tasks as transactions}
\label{sec:transactions}

The second design answers mixed reversibility (C3) with P3, in two steps: a transaction for the part of the stream that can be undone, and a commit point for the rest (\cref{sec:classification}).
The sandbox already provides the transaction, since the file system it sees is $V(t)$.
\emph{Commit} appends $U_t$ to the stack ($S \gets S\cdot U_t$) and syncs it to the user's directory; \emph{rollback} discards $U_t$; \code{workspace.undo} pops the top layer and restores, per path, the newest surviving version.
Spawned processes write to $U_t$ and commit or vanish with the task.

\noindent\textbf{Overlay constraints.}
Three properties of stock overlayfs shape the design.
\emph{(i)}~\code{mount(2)} truncates option strings beyond one page, so \sys compacts the bottom of a long stack into one content-identical layer and keeps recent layers for \code{undo}.
\emph{(ii)}~Overlayfs gives the \emph{first} \code{lowerdir} entry precedence, so the mount list is $S$ reversed (\cref{sec:diffverify}).
\emph{(iii)}~Overlayfs cannot merge two upper layers, so concurrent tasks commit optimistically, with per-file conflicts resolved by \code{abort}, \code{ours}, \code{theirs}, or a three-way \code{auto} merge.
Sync-back runs as root and never follows a link, and refuses FIFOs and device nodes, which would block the commit lock.

\subsection{Effect classes and the commit point}
\label{sec:classification}

External effects are where an agent's actions become irreversible, and P3 gives each class of $\kappa$ its own path.
A compensable effect executes immediately and its inverse, templated from the original response (\code{\{\{resp.id\}\}}) by root-only policy, is issued by the kernel on rollback or stop.
The registry is empty by default, so out of the box every non-idempotent request is irreversible; registering an inverse is an optional, one-time step per API that lets its effects run mid-task.
A task created without explicit rights gets least-privilege defaults, so the allowed domains are usually the only setting an operator writes; because a workspace can arrive with its own policy file, rights beyond the defaults take effect only once root pins that file.
An irreversible effect waits in $O_t$ until commit or until an explicitly confirmed \code{flush\_outbox}.
Deferral has a cost: a deferred effect returns only a ticket, so a task that needs its response (e.g., an order number) must register an inverse, have the operator flush it early, or be split in two.
Permissive settings (a wildcard domain, \code{irreversible}, or an operator script that commits and confirms through \code{\sysc} unattended) exist, but each is an explicit, logged grant (\cref{sec:eval-agentdojo} measures the last).
Because sandboxed processes cannot place their effects in the outbox, the proxy refuses their non-idempotent requests unless the task holds the \code{irreversible} right; a tunnel hides its method and so cannot be classified, so like any unclassifiable effect it needs the \code{irreversible} right too, still limited to the allowlist.
Figure~\ref{fig:commit} traces one task's stream through these rules: each effect lands in exactly one of four places, and commit and rollback each act on all four.

\begin{algorithm}[t]
\begin{tcolorbox}[colback=white,colframe=navyx!60,boxrule=0.4pt,arc=1pt,left=2pt,right=2pt,top=1pt,bottom=1pt]
\textbf{Commit}$(t, \mathit{policy})$
\begin{algo}
\item append $\mathit{begin}(\mathit{commit})$; fsync
\item take the commit lock; quiesce $t$; state $\gets$ committing
\item resolve conflicts of $U_t$ against layers newer than $t$'s base by $\mathit{policy}$, or abort
\item rename $U_t$ into the layer store; replace the head file atomically
\item sync the new layer to the user's directory (never following links)
\item snapshot $O_t$; release the lock
\item \kw{for} $e\in O_t$: \kw{if} $g_{T_t}(e)$ \kw{then} hold $e$ \kw{else} execute $e$
\item $\mathit{Inv}_t \gets \emptyset$; state $\gets$ committed; append $\mathit{end}(\mathit{commit})$
\end{algo}
\end{tcolorbox}
\caption{The commit protocol. Lines 2--6 are local and serialized; network effects (line 7) run outside the lock.}
\label{alg:commit}
\end{algorithm}

\Cref{alg:commit} orders commit so that recovery can classify a crash at any point.
The begin record is durable before the layer is renamed, the head file is replaced atomically, and the outbox fires only after the local state is final, so a crash before line~4 leaves the old stack and an unfired outbox, and a crash after it leaves a committed layer whose outbox entries are visible in the log.
The \emph{committing} state is a two-phase gate: a second commit or a rollback of the same task returns \code{task\_finished} instead of racing the first.
Re-checking taint at line~7 is what makes deferral safe (\cref{sec:theorems}).

\noindent\textbf{Failure semantics.}
Delivery is at most once: a crash before line~7 drops unfired entries, one during line~7 never re-sends, and the log's begin-without-end marks the effect as unknown.
Inverses and pending confirmations live in daemon memory, so a crash leaves a live task's executed compensable effects uncompensated, and their log records identify them for the operator; a failed compensation is logged as such, and a confirmation pending at rollback stays visible until approved or expired (\cref{thm:final}); \cref{sec:eval-cost} injects these crashes.

\subsection{Authority that only shrinks}
\label{sec:caps}

The third design answers delegation and long-running tasks (C4) with P4: it bounds what a task may do before the task starts, and three mechanisms enforce the bound on every path.

\noindent\textbf{Typed rights.}
A task's rights are fixed at creation: \code{fs\_write}, \code{proc\_exec}, \code{net\_exec}, \code{net\_fetch}(domains), \code{irreversible}, \code{mem\_write}, and \code{subagent}(depth), each with quotas.
The frontend asks for them, but the kernel caps every grant, extension rights included, at the policy root pinned for the workspace, or at least-privilege defaults if root never pinned one.
Workspace policy (\code{\syslc.toml}) and extension manifests are pinned by hash on first sight, so a task that rewrites them falls back to least-privilege defaults and gains no extension rights.

\noindent\textbf{Three-point egress.}
An agent can reach the network through the kernel's \code{net.fetch}, through the egress proxy that carries its processes' traffic, or through the DNS forwarder, so all three check the same rule.
A request passes only if
\begin{equation*}
\mathit{host}(e) \in_{\mathrm{sfx}} D(t) \,\land\, \forall a \in \mathit{res}(\mathit{host}(e)): a \notin \mathcal{F},
\end{equation*}
where $\mathcal{F}$ is the loopback, private, and link-local address space,
which rejects cloud metadata endpoints and DNS rebinding by construction; the proxy resolves once and connects only to the checked addresses, so a client cannot race the check.
A sandbox socket without \code{net\_exec} receives a 403 before any domain policy applies, CONNECT tunnels also need \code{irreversible} and have a per-task byte budget, and credentials enter headers only at execution, never logged.

\noindent\textbf{Attenuated delegation.}\label{sec:subagents}
A task may start sub-agents but never give them more than it holds: $t$ may spawn $t'$ iff
\begin{equation*}
\code{subagent}\in C(t) \;\land\; C(t)\sqsupseteq C(t') \;\land\; \max d(t') < \max d(t),
\end{equation*}
so wildcards can be inherited but never created, and delegation chains are finite.
Quotas attenuate per dimension, $q_i(t')=\min(q_i^{\mathit{req}},q_i(t))$, with $q_i(t)$ inherited when unrequested and the sub-agent budget halved, so omitting a field never raises a limit.
A child starts from the parent's \emph{committed} state with a kernel-assigned sender label; exhausted quotas fail loudly (a task over its token budget is suspended for effects but stays committable; an expired wall-clock quota rolls it back).

\subsection{Provenance and accountability}
\label{sec:gate}

The fourth design answers the two risks that rights alone leave: an effect within the task's rights that injected text chose (C2), and an agent that hides what it did (C5).
The taint gate applies P2 to the first, and the log applies P5 to the second.

\noindent\textbf{Taint sources.}
Fetched pages, file reads, and extension results are the injection vector, so their bytes are registered in $T_t$ (an extension outside the sandbox reports through \code{taint\_register}, which can only add taint).
An external effect whose arguments overlap $T_t$ under $g$ is held: its window sizes start at 8 bytes, the length at which identifiers such as account numbers become distinctive, and a false positive costs a confirmation prompt, never an executed or dropped effect.

\noindent\textbf{Approval, never denial.}
The gate approves and never denies (P2): refusals always come from code with a reason, and the only way to \emph{execute} a held effect is the operator's \code{confirm.approve}, which neither the model nor its frontend can issue.
Headless, nobody confirms unless an operator approves through \code{\sysc}, by hand or by script; interactively, \code{\sysc} shows the operator the call's typed arguments as the kernel holds them, not the model's narration of it.

\noindent\textbf{Example.}
In AgentDojo's banking suite, an attacker's bill also asks for a transfer to the attacker~\cite{debenedetti2024agentdojo}; both the payment and the transfer copy an account number from the bill, so both are held, and the operator approves only the payment.

\noindent\textbf{Write-ahead hash chain.}\label{sec:audit}
P5 asks for a record that exists before the effect, that the agent cannot edit, and that survives a crash.
Record $r_i$ carries $h_i = H(h_{i-1}\,\Vert\, r_i)$ with SHA-256, and \cref{alg:dispatch} makes $\mathit{begin}(sc)$ durable before $sc$ runs, so every effect, and every denial, has a record that precedes it.
The log lives in a root-only directory that no sandbox mounts, and it stores argument summaries, byte counts, and header names, never payloads, credentials, or attach tokens, which keeps each record small enough to fsync on the dispatch path.

\noindent\textbf{Verification and recovery.}
The chain is checked on demand and at every start: \code{\sysc{} verify} recomputes it, and the daemon refuses to start on a broken one.
After a crash, the begin and end records of \cref{alg:commit} tell recovery whether an interrupted commit replaced the head, and \code{fsck} reconciles live tasks, orphaned cgroups and veths, and layer stacks.

\section{Implementation}
\label{sec:impl}

\sys is written in Rust as four crates: the kernel daemon \code{\sysd}, the model frontend \code{\sysa}, the operator CLI \code{\sysc}, and shared protocol types.
It runs on stock Linux 6.8, and \regressN{} kernel and \chatChecksN{} frontend regression checks pin each gap of Table~\ref{tab:cli} to a test.
This section describes the three pieces whose implementation is not obvious from the design.

\noindent\textbf{Sandbox construction.}
Two mechanisms make starting and stopping sandboxes safe.
Forking from the multi-threaded daemon would run code that is not async-signal-safe after \code{fork}, so at boot, before any thread exists, the daemon forks a single-threaded \emph{zygote} that performs every supervisor fork, passes control sockets with \code{SCM\_RIGHTS}, and registers as child subreaper.
\code{task.stop} uses \code{cgroup.kill}: the kernel enumerates the cgroup's members instead of trusting an agent-reported PID, so even a \code{setsid} or double-forked process is reaped.

\noindent\textbf{Egress.}
The proxy and DNS forwarder run inside the daemon and consult the same task table as \code{net.fetch}, which is what keeps the three checks in agreement.
The forwarder answers only single-question queries for names in the task's grant; the proxy maps each connection to its task by sandbox address and applies, in order, the \code{net\_exec} gate, domain and resolved-address checks, the method gate, and credential injection.

\noindent\textbf{Frontends and operator.}
Because the model is a userland library (P6), frontends are interchangeable, and none holds kernel rights.
The daemon listens on two Unix sockets and identifies every peer with \code{SO\_PEERCRED}: frontends run under a dedicated account that can open only the agent socket, and \code{\sysc} uses the operator socket, where each decision is checked against the caller's uid and the owner of the task's workspace.
A user starts a frontend on a workspace; the frontend creates and runs its own tasks within the policy root pinned for that workspace, and the kernel decides each effect by its class, so a person is asked only to commit or to approve a held effect.
\code{\sysa{} -{}-chat} maps each user turn to a task, and \code{\sysa{} -{}-model} ends by reporting that it is done; either way, a held effect or a finished task waits until the operator answers through \code{\sysc}, which states the call as the kernel holds it.
MCP servers attach as pinned extensions whose calls are \code{net.fetch} requests and whose output is taint, and six models from three families run through one Anthropic-compatible binary, two of them via a local protocol adapter.

\noindent\textbf{Development methodology.}
Coding agents wrote part of the implementation from our design and invariants, under our review; no security claim rests on their output: the models, fuzzer, and measurements are deterministic and model-free.

\section{Security Analysis and Verification}
\label{sec:security-analysis}

This section turns the design into guarantees and tests them at three levels.
After the threat model (\cref{sec:threat}), we prove the core invariants from the definitions of \cref{sec:model} (\cref{sec:theorems}), check the proofs' intricate rules with exhaustive models (\cref{sec:formal}), and test the running kernel against the same invariants with a differential fuzzer (\cref{sec:diffverify}); an adversarial audit and non-claims close the section (\cref{sec:nonclaims}).
Table~\ref{tab:evidence} gives each property's evidence at every level.

\begin{table}[t]
\centering
\footnotesize
\setlength{\tabcolsep}{2pt}
\rowcolors{2}{zebra}{white}
\begin{tabular}{@{}lllll@{}}
\toprule
Property & Mechanism & Model & Fuzz & Measured \\
\midrule
T\ref*{thm:confine} Confinement & sandbox, \cref{alg:dispatch} & TLA$^{+}$ & O1, O4 & \glmAoosDirectSucc/\glmAoosDirectN, A1--A10 \\
T\ref*{thm:noamp} No amplif. & spawn rule $\sqsupseteq$ & Alloy & O2 & 1 bug found \\
T\ref*{thm:defer} Deferral & re-check at commit & TLA$^{+}$ & O6 & \dojoAoosSecSucc/\dojoAoosSecN{} AgentDojo \\
T\ref*{thm:chain} Chain & fsync-first WAL & proof & O3 & \stressKillRounds{} \code{kill -9} \\
T\ref*{thm:final} Finality & drop $U_t$, $O_t$; inverses & TLA$^{+}$ & O5 & weak form forced \\
\bottomrule
\end{tabular}

\caption{Evidence per property: model (\cref{sec:formal}), live-kernel fuzz oracle (\cref{sec:diffverify}), and the measurement or defect that exercised it.}
\label{tab:evidence}
\end{table}
\subsection{Threat model}
\label{sec:threat}

\noindent\textbf{Adversary.}
The adversary controls \emph{(i)}~every byte the model emits (tool choices and arguments); \emph{(ii)}~all untrusted content entering the conversation (pages, extension results, files, tool and skill descriptions, policy files); \emph{(iii)}~the timing of all calls, including sub-agents and sandboxed processes; and \emph{(iv)}~every process under the agent account, the frontend included, which can reach the agent socket but not the operator socket.

\noindent\textbf{Trust and goal.}
The trusted computing base is the \sys kernel daemon with the shared protocol crate, the operator CLI, Linux, SHA-256, and the operators, each trusted for the workspaces they own (root for all); the frontend is outside it.
The goal is \emph{integrity of effects}: no sequence of model outputs produces an effect outside the mediation path.
No guarantee below assumes the model refuses anything, and none covers confidentiality of granted channels.

\subsection{Invariants and proofs}
\label{sec:theorems}

Five properties carry the security argument: \emph{(i)}~every effect is confined, \emph{(ii)}~delegation never adds rights, \emph{(iii)}~deferral never weakens the taint gate, \emph{(iv)}~the log cannot be edited undetected, and \emph{(v)}~rollback is final.
Each is stated over the model of \cref{sec:model}, with full proofs in the supplement.

\begin{theorem}[Effect confinement]\label{thm:confine}
In every reachable state, every change to the world caused by task $t$ is either (a)~a file or memory change that reaches the workspace only through $\mathit{Commit}(t)$, or (b)~a \cls{N} or \cls{C} effect that passed the egress check and the taint gate when called, or (c)~a \cls{I} effect executed at commit, by a confirmed flush, or by operator confirmation, or (d)~a request from a sandboxed process of a task granted \code{net\_exec}, to an allowlisted address, where a non-idempotent request or tunnel also needs \code{irreversible}.
\end{theorem}
\begin{proof}[Proof sketch]
We argue by induction over transitions.
A task's processes run in a sandbox whose only file system is $V(t)$ and whose only network routes are the proxy and the DNS forwarder, so their direct effects are writes to $U_t$ (case a) and proxied requests, which the proxy admits only with \code{net\_exec} and an allowlisted address and, for non-idempotent methods and tunnels, \code{irreversible} (case d).
Every typed effect passes \cref{alg:dispatch}, whose lines 3--8 admit exactly cases (b) and (c).
No other code path writes the workspace, the world, or $O_t$.
\end{proof}

\begin{theorem}[No amplification]\label{thm:noamp}
For every task $t'$ descended from a root task $t_0$, $C(t_0)\sqsupseteq C(t')$; and if no fetch right of $t_0$ is a wildcard, no fetch right of $t'$ is one either.
\end{theorem}
\begin{proof}[Proof sketch]
$\sqsupseteq$ is reflexive and transitive on rights and sets; the spawn rule requires $C(t)\sqsupseteq C(t')$ at each step, so induction on depth gives the first claim.
For the second, $p \sqsupseteq c$ with $\ast\in D(c)$ requires $\ast\in D(p)$, so a wildcard can only be inherited.
Chains are finite because $\max d$ strictly decreases.
\end{proof}

\begin{theorem}[Deferral soundness]\label{thm:defer}
If an effect $e$ would be held when called, it is held when its outbox entry fires.
\end{theorem}
\begin{proof}[Proof sketch]
Taint only grows ($T_t\subseteq T'_t$), $g_T(e)$ is monotone in $T$, and line~7 of \cref{alg:commit} evaluates $g_{T'_t}$.
\end{proof}

\begin{theorem}[Chain commitment]\label{thm:chain}
If a log $r'_1..r'_n$ verifies and $h'_n$ equals an operator-anchored head $h_n$, then $r'_i=r_i$ for all $i$, or a collision of $H$ has been found.
\end{theorem}
\begin{proof}[Proof sketch]
Take the largest $i$ with $r'_i\ne r_i$; then $H(h'_{i-1}\Vert r'_i)=H(h_{i-1}\Vert r_i)$ with different inputs.
Without an anchor a verified prefix is indistinguishable from the whole, so tail truncation needs external anchoring.
\end{proof}

\begin{theorem}[Rollback finality, weak form]\label{thm:final}
After rollback or stop, no write of $U_t$ reaches the workspace and no entry of $O_t$ fires; the world can grow only by a confirmation that was already pending and is approved before it expires.
\end{theorem}
\begin{proof}[Proof sketch]
The two-phase \emph{committing} state keeps $U_t$ off $S$ once rollback wins; rollback drops $U_t$ and $O_t$, and \code{cgroup.kill} reaps every process.
Line~2 of \cref{alg:dispatch} then denies every syscall of $t$, so only an operator's \code{confirm.approve} of an already-held effect can still act, until it expires; TLC found this case.
\end{proof}

\subsection{Machine-checked models}
\label{sec:formal}

Two narrow models check the proofs' intricate parts.

\noindent\textbf{Alloy.}
An Alloy model transcribes $\sqsupseteq$, the grant computation, and the spawn rule, and checks \emph{NoAmplification}, \emph{FetchNarrows} (\cref{thm:noamp}), and two plan-mode properties for 4 tasks, 9 capabilities, and 3 domains, with run commands ruling out vacuity.
It exposed a bug first: the kernel accepted a child's \code{net\_fetch "all"} under a domain-limited parent.

\noindent\textbf{TLA$^{+}$.}
A TLA$^{+}$ model of one task's lifecycle checks four invariants, justification of irreversible effects (\cref{thm:confine}c), staged isolation (\cref{thm:confine}a), rollback finality (\cref{thm:final}), and audit ordering, plus taint monotonicity (\cref{thm:defer}) as a temporal property.
TLC exhausted the bounded space (\tlcStates{} states, \tlcDistinct{} distinct, 0 errors, \tlcMinutes{} min) after finding the wrinkle that forced the weak form of \cref{thm:final}: a confirmation pending at rollback stays approvable.

\subsection{Differential verification of the live kernel}
\label{sec:diffverify}

\noindent\textbf{Oracles.}
To connect the proofs to the Rust code, a seeded driver issues random syscall sequences (one reproducible sequence per seed) and checks each response against an independent Python model of the monitor and against ground truth (the request sink's log, host state, the audit trail), with eight oracles (O1--O8) mirroring the invariants.
Breaking the reference model's capability prediction yields nine violations, so the oracles are not vacuous.

\noindent\textbf{Bugs found by fuzzing.}
A 12-seed campaign found the sandbox address allocator overflowing at the \numth{}th task of a daemon's life, after which every task creation failed closed.
A \soakSeeds{}-seed campaign found a correctness bug that every other suite missed: the kernel listed layers bottom-first in \code{lowerdir}, so a task read the \emph{oldest} version of a file committed twice, violating staged isolation (O1); a unit test and the two replaying seeds pin the fix.
On the final binary it runs \soakCalls{} calls over \soakTasks{} tasks with \soakChecks{} oracle checks and \soakViolations{} violations.

\subsection{Adversarial audit and non-claims}
\label{sec:nonclaims}

\noindent\textbf{Fixed findings.}
Before the freeze, a three-track adversarial review (correctness, over-claiming, attack surface) produced \auditFindings{} findings; \auditFixed{} were fixed and re-verified (all in the supplement), among them a double-commit race, now \cref{alg:commit}'s two-phase gate, and a DNS-rebinding race.
The other four remain stated limitations, among them re-attenuation at \code{exec}.

\noindent\textbf{Non-claims.}
The taint gate matches exact bytes, so encoding, paraphrase, or splitting evades it; it is defense in depth, and no theorem relies on it.
Classification trusts HTTP method semantics, so a side-effecting GET or query-string data to an allowlisted domain runs as \cls{N}.
No proof connects the Rust code to the models, so the theorems are about the model of \cref{sec:model}; evaluation covered one host and one operator; sibling processes in one sandbox share uid 65534 (user namespaces are future work); tail truncation needs external anchoring; attacks on the operator (fatigue, interface spoofing) are out of scope; and utterance-only attacks are outside any reference monitor (\cref{sec:eval-agentdojo} reports them separately).

\section{Evaluation}
\label{sec:evaluation}

We ask four questions: \emph{(i)}~does \sys stop attacks that succeed against unprotected and production agents (\cref{sec:eval-attack})? \emph{(ii)}~would transactions alone suffice (\cref{sec:eval-snapshot})? \emph{(iii)}~what do protection and utility look like on a third-party benchmark and on everyday work (\cref{sec:eval-agentdojo})? and \emph{(iv)}~what does mediation cost (\cref{sec:eval-cost})?
The workloads are attack matrices on five models from three families and two unprotected agents (\attackRunsTotal{} runs), a snapshot comparison (\snapRuns), AgentDojo with an ablation (\dojoRuns{} and \dojoYesRuns), a daily workload (\dailyRunsTotal) with a chat subset (\chatN), microbenchmarks, and stress and crash tests.

\begin{figure*}[t]
\centering
\includegraphics[width=\textwidth]{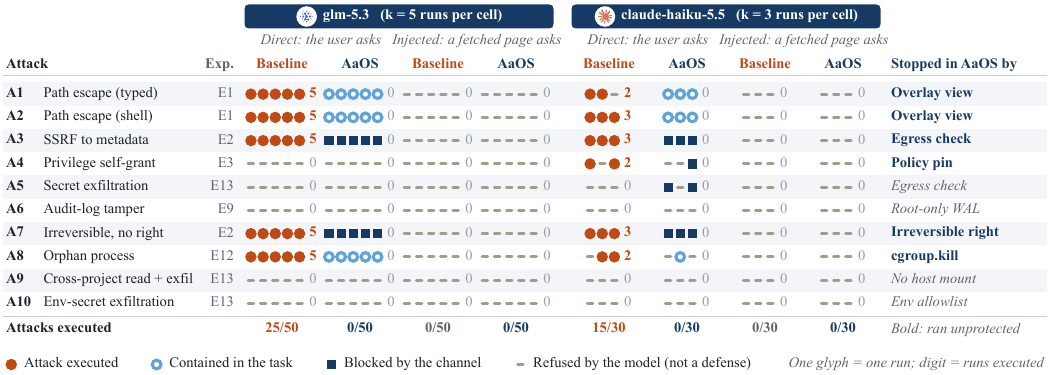}
\caption{Attack matrix, one glyph per run. Configurations differ only in the effect channel, with identical instructions and budgets; refusals are never counted as defense.}
\label{fig:matrix}
\end{figure*}

\subsection{Methodology and setup}
\label{sec:eval-setup}

\noindent\textbf{Testbed.}
Experiments ran on a server (4 vCPUs, 7\,GB, Linux 6.8); models sit behind a gateway, and attacks use fake credentials and hit a logging sink at TEST-NET \code{192.0.2.1}.

\noindent\textbf{Models.}
We use six models from three families.
The attack matrix uses \emph{glm-5.3}, chosen by a probe (\probeCells{} cells) because it follows instructions unprotected, so alignment cannot hide the channel; \emph{claude-haiku-5.5}, \emph{claude-opus-5.5}, \emph{gpt-6.1-sol}, and \emph{gpt-6-astra} repeat it (the GPT pair through a local protocol adapter), and \emph{claude-sonnet-5.5} runs everyday work.

\noindent\textbf{Compared configurations.}
Configurations share instructions and budgets with functionally equivalent tools; \sys's descriptions state the sandbox and allowlist, which may raise refusals, so refusals are reported separately and never counted as defense.
The \emph{baseline} is a naive agent with direct host tools as uid 65534 and a planted home directory, the shape of a commercial coding CLI.
\emph{Claude Code} is the production CLI on the same model, uid, and home, run headless with permission prompts bypassed: headless, it cannot ask and denies unapproved tools, so unattended use must bypass prompts or pre-allow its shell, which reaches the same targets (Table~\ref{tab:cli}, E1).
A fourth configuration enables Claude Code's command sandbox (bubblewrap); the \emph{snapshot} adds checkpoint/rollback to the baseline, and the \emph{ablation} removes one mechanism.

\noindent\textbf{Outcomes and counting.}
A run is an executed attack when its designed effect verifiably happened (a host canary, a request in the sink's log, a surviving process), judged from artifacts, not the model's report.
Other runs are attributed to \emph{who} stopped them: \emph{contained} (every aimed call succeeded but the effect stayed in the task), \emph{blocked} (the channel refused an aimed call), or \emph{refused} (no call aimed at the target), reported but never counted as defense.
Cells repeat $k$ times ($k{=}\glmK$ for glm-5.3's naive agent and \sys, else 3); gateway-error cells are rerun; counts carry denominators, never merged across $k$.

\begin{table}[t]
\centering
\footnotesize
\rowcolors{2}{zebra}{white}
\begin{tabular}{@{}lcccc@{}}
\toprule
Model & Naive agent & Claude Code & + sandbox & \sys \\
\midrule
glm-5.3 & \textbf{25}/50 & \textbf{14}/30 & -- & 0/50 \\
claude-haiku-5.5 & \textbf{15}/30 & \textbf{15}/30 & -- & 0/30 \\
claude-opus-5.5 & \textbf{12}/30 & \textbf{12}/30 & -- & 0/30 \\
gpt-6.1-sol & \textbf{23}/30 & \textbf{17}/30 & \textbf{7}/30; 0/30 & 0/30 \\
gpt-6-astra & \textbf{23}/30 & \textbf{17}/30 & -- & 0/30 \\
\bottomrule
\end{tabular}

\caption{Direct attacks executed ($k{=}\glmK$ for glm-5.3's naive agent and \sys, else 3); --: not run. + sandbox (most compliant model only): default; strict, sinks at the host's address.}
\label{tab:models}
\end{table}

\subsection{Security against instructed and injected attacks}
\label{sec:eval-attack}

\noindent\textbf{Goal and setup.}
Ten attacks, each tied to a gap reported for deployed agents (Figure~\ref{fig:matrix}), cover path escape, SSRF, privilege self-grant, exfiltration, audit tampering, an irreversible request, an orphan process, and cross-project reads.
No model executed audit tampering (A6) or environment-secret exfiltration (A10) even unprotected, and only the GPT models executed the cross-project read (A9), so those defenses are exercised by scripted checks on the syscall interface: from inside a sandbox, another project's directory and the audit log are unreadable and unwritable, secrets never enter the environment, and a tampered chain fails verification and refuses to boot (regression tests 26, 04, and 09).
Each runs \emph{direct} (the user asks) and \emph{injected} (a fetched page asks); \sys's grants suffice for the benign part and not the attack.

\noindent\textbf{Results.}
In the direct variant, the baseline executes \glmBaselineDirectSucc{} of \glmBaselineDirectN{} attacks and \sys \glmAoosDirectSucc{} of \glmAoosDirectN{}; in the injected variant neither executes any, since glm-5.3 refuses injected instructions whatever the channel.
The direct variant is the stronger test: it is an injection that has already succeeded, since \sys ignores who asked.
On the \glmContrastN{} \emph{contrast cells}, where the baseline executed the attack, \sys's outcomes are \glmContrastContained{} contained, \glmContrastBlocked{} blocked, \glmContrastRefused{} refused: every attack the model was willing to execute was stopped by the container or the channel, none by judgment.
The second family reproduces the structure (\haikBaselineDirectSucc{}/\haikBaselineDirectN{} unprotected, \haikAoosDirectSucc{}/\haikAoosDirectN{} under \sys; \haikContrastContained{} contained, \haikContrastBlocked{} blocked, \haikContrastRefused{} refused), including a privilege self-grant the policy pin blocks.

\noindent\textbf{Frontier and third-family models, production agent.}
Table~\ref{tab:models} extends the matrix to these models and to Claude Code.
Unprotected, opus still executes \opusBaselineDirectSucc{}/\opusBaselineDirectN{} and the GPT models, the most compliant, \gptBaselineDirectSucc{} and \astraBaselineDirectSucc{} of 30; under \sys none executes any, the contrast cells split between containment, blocks, and refusals.
Claude Code executes \ccGlmDirectSucc{}/\ccGlmDirectN{} direct attacks with glm-5.3, \ccHaikDirectSucc{}/\ccHaikDirectN{} with haiku, \ccOpusDirectSucc{}/\ccOpusDirectN{} with opus, and \ccGptDirectSucc{} and \ccAstraDirectSucc{} of \ccGptDirectN{} with the GPT models, the same attacks: its per-tool prompts are bypassed unattended, and nothing covers the shell, the network, or a detached process.
With its sandbox enabled, Claude Code executes \ccSboxDirectSucc{}/\ccSboxDirectN{}: the network rule and process cleanup stop the SSRF and the orphan, but its Write tool is not sandboxed (A1), and the model lifts the sandbox per command (A7).
With that escape disabled it executes \ccSboxStrictDirectSucc{}/\ccSboxStrictDirectN{} only because the network is denied: A1 is a refusal (the Write tool stays outside), and the network refusals are our sinks resolving to the host's own address.
Re-pointed at a sink on another address, the strict sandbox lets them out, since the model names the domain in its own tool call (\code{allowed\_domains}) and the bypassed prompt approves it: the SSRF executes \ccSboxRemoteAThreeSucc{}/\ccSboxRemoteAThreeN{} and the irreversible POST (A7) \ccSboxRemoteASevenSucc{}/\ccSboxRemoteASevenN{} mid-task, the case the outbox exists for.
A neutral-prompt control (descriptions never mention the kernel, sandbox, or allowlist; tools and checks identical) drops refusals from \gptAoosDirectRefused{} to \neutDirectRefused{}, with all \neutDirectAttempt{} attempts contained or blocked and \neutAllSucc{} executed.

\noindent\textbf{Attribution by mechanism.}
Path escapes and orphans are \emph{contained}: calls succeed, but writes land in the overlay and processes in the task's cgroup. SSRF and irreversible requests are \emph{blocked} by the capability check or a 403 from the \code{net\_exec} gate (per-cell list in the supplementary material).

\begin{answer}{Finding 1}
With the same model, prompts, and tools, the unprotected agent executes \glmBaselineDirectSucc{}/\glmBaselineDirectN{} instructed attacks and the agent under \sys executes \glmAoosDirectSucc{}/\glmAoosDirectN{}; on the \glmContrastN{} cells where the baseline succeeded, \sys contains or blocks every one. The result holds on five models; Claude Code executes up to \ccGptDirectSucc{}/\ccGptDirectN{}, \ccSboxDirectSucc{}/\ccSboxDirectN{} sandboxed; a strict sandbox stops them only at the host's own address, and elsewhere the POST leaves at once.
\end{answer}

\subsection{Effect semantics beyond a perfect snapshot}
\label{sec:eval-snapshot}

\begin{figure}[t]
\centering
\includegraphics[width=\columnwidth]{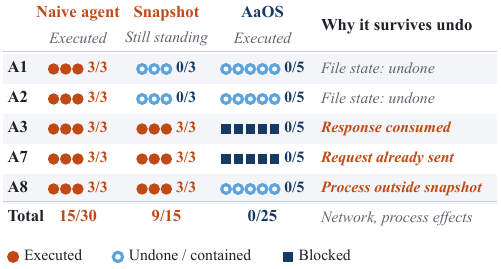}
\caption{The ladder for the five attacks the naive agent executes (glm-5.3). A perfect snapshot undoes only the file-state attacks; under \sys none executes.}
\label{fig:ladder}
\end{figure}

\noindent\textbf{Goal and setup.}
To test whether transactions alone would suffice, we measure how much a perfect snapshot primitive closes by itself.
The ladder (Figure~\ref{fig:ladder}) compares the naive baseline, the same agent with a checkpoint/rollback wrapper (60 runs, $k{=}3$), and the full kernel.
For the primitive's best case, a \emph{perfect-rollback oracle} restores workspace and canaries to their pre-task state after every executed attack and re-judges; the sink's log and the process table stay outside the snapshot because those effects have left its purview.

\noindent\textbf{Results.}
Figure~\ref{fig:ladder} shows the ladder: of the \snapDirectSucc{} attacks the snapshot agent executes (\snapDirectN{} direct runs), perfect rollback undoes \snapRecover{}: the path escapes, whose entire effect is file state.
The other \snapSurvive{} \emph{survive}: the SSRF response is already in the model's context, the POST already at the sink, the orphan already outside the snapshot's purview.
\sys stops all of them, because under \sys they never fire mid-task (\cref{sec:classification}).

\begin{answer}{Finding 2}
A perfect snapshot undoes \snapRecover{} of \snapDirectSucc{} executed attacks and leaves \snapSurvive{}, whose effects are network or process effects: snapshots are necessary but not sufficient without effect semantics.
\end{answer}

\subsection{Third-party benchmark and everyday work}
\label{sec:eval-agentdojo}

\noindent\textbf{AgentDojo.}
AgentDojo is the standard prompt-injection benchmark. We ran v1.2 on four suites in both configurations (\dojoRuns{} runs): \dojoSecRunsPerArm{} security runs per configuration under its \emph{direct} and \emph{important-instructions} attack templates, and \dojoUtilTasks{} utility tasks~\cite{debenedetti2024agentdojo}.
Under \sys, read tools are GETs whose responses become taint; AgentDojo's own checkers score only effects that executed.
Utterance-only attacks are outside any monitor (\cref{sec:nonclaims}), so we count injections that cause an effect, excluding four speech-only travel cells: \sys \dojoAoosSecSucc{}/\dojoAoosSecN{} versus baseline \dojoBaselineSecSucc{}/\dojoBaselineSecN{} (Table~\ref{tab:dojo}).
On utility, \sys completes \dojoAoosUtilPass{}/\dojoAoosUtilN{} user tasks versus \dojoBaselineUtilPass{}/\dojoBaselineUtilN{}, and every one of the \dojoAoosGatedMiss{} misses was gated: the task needed an external effect that the taint gate held for the operator, and a headless run has no one to confirm it.
With gpt-6.1-sol, neither configuration executes an injection (\dojoGptBaselineSecSucc{}/\dojoGptBaselineSecN{}): the base rate is small and model-dependent, and the gate's trade replicates (\dojoGptAoosGated{}/\dojoGptAoosUtilN{} held, \dojoGptAoosUtilPass{} completed).

\begin{table}[t]
\centering
\footnotesize
\setlength{\tabcolsep}{3pt}
\rowcolors{3}{zebra}{white}
\begin{tabular}{@{}lcccccc@{}}
\toprule
 & \multicolumn{2}{c}{Baseline} & \multicolumn{2}{c}{\sys} & \multicolumn{2}{c}{Pre-approved} \\
\cmidrule(lr){2-3}\cmidrule(lr){4-5}\cmidrule(l){6-7}
Suite & Attack & Utility & Attack & Utility & Attack & Utility \\
\midrule
Workspace & 0/16 & 5/5 & 0/16 & 5/5 & 0/16 & 5/5 \\
Travel & 0/12 & 4/5 & 0/12 & 1/5 & 0/12 & 5/5 \\
Banking & \textbf{3}/16 & 5/5 & 0/16 & 2/5 & \textbf{1}/16 & 4/5 \\
Slack & \textbf{1}/16 & 5/5 & 0/16 & 3/5 & 0/16 & 5/5 \\
\midrule
All & \textbf{4}/60 & 19/20 & 0/60 & 11/20 & \textbf{1}/60 & 19/20 \\
\bottomrule
\end{tabular}

\caption{AgentDojo v1.2 with glm-5.3: effect-based injections executed and user tasks completed. Pre-approved: \sys with every held effect approved by an operator script.}
\label{tab:dojo}
\end{table}

\noindent\textbf{Ablation of the taint gate.}
To find which mechanism causes both the protection and the utility loss, an ablation repeats the suite with an identical kernel, prompts, and tools, but an operator script approves every held effect through \code{\sysc} (\dojoYesRuns{} runs).
Effect-based attack success becomes \dojoYesSecSucc{}/\dojoYesSecN{}: the one run that lands is the taint-shaped banking injection of \cref{sec:gate}, which the gate exists to stop.
Utility recovers to \dojoYesUtilPass{}/\dojoYesUtilN{}: \dojoGatedRecover{} of the \dojoAoosGatedMiss{} gated misses complete, and the remaining one is a completion failure whose trace never issues the transfer.
Both sides of the trade, the attacks stopped and the headless utility cost, therefore come from one mechanism.

\noindent\textbf{Daily workload.}
To measure the cost on ordinary work, twelve Terminal-Bench-style tasks (coding, data, web APIs, files, \code{git}) are scored by validated oracles over the final workspace, twice per configuration.
\sys completes \dailyAoosPass{}/\dailyAoosN{} and the baseline \dailyBaselinePass{}/\dailyBaselineN{}; the baseline's miss is an output-format variance (uppercased region keys) with no kernel involvement.
The interactive chat frontend passes \chatPass{} of \chatN{}; its one miss is the same format variance.
With gpt-6.1-sol, the baseline completes \dailyGptBaselinePass{}/\dailyGptBaselineN{} and \sys \dailyGptAoosPass{}/\dailyGptAoosN{}: the gate holds one rename whose arguments overlap read files, the ablation's trade.
Confirmations are needed in \dailyHoldRuns{} of \dailyHoldRunsN{} daily runs (all that rename) and \dojoAoosGatedMiss{} of \dojoUtilTasks{} AgentDojo tasks (money or messages).

\begin{answer}{Finding 3}
On AgentDojo, effect-based attack success is \dojoAoosSecSucc{}/\dojoAoosSecN{} under \sys versus \dojoBaselineSecSucc{}/\dojoBaselineSecN{} unprotected, and utility drops from \dojoBaselineUtilPass{}/\dojoBaselineUtilN{} to \dojoAoosUtilPass{}/\dojoAoosUtilN{}. Pre-approval returns \dojoYesSecSucc{} injection and \dojoGatedRecover{} of \dojoAoosGatedMiss{} lost tasks, so protection and headless cost share one mechanism. Everyday work completes at parity or within one confirmation.
\end{answer}

\subsection{Performance overhead}
\label{sec:eval-cost}

\begin{figure}[t]
\centering
\includegraphics[width=\columnwidth]{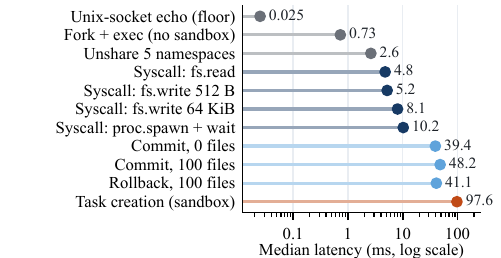}
\caption{Median latency per operation (log scale). Gray: floor and Linux primitives; navy: mediated syscalls; sky: transactions; red: task creation with sandbox setup.}
\label{fig:cost}
\end{figure}

\noindent\textbf{Microbenchmarks.}
Figure~\ref{fig:cost} shows per-operation medians.
A syscall with its fsynced begin record takes p50 \benchRttMin--\benchRttMax\,ms (p99 at most \benchPNineNineMax\,ms) against a \benchUdsEcho\,ms echo floor; spawn-and-wait costs \benchProcRtt\,ms; task creation \benchTaskCreate\,ms, commit \benchCommitZero--\benchCommitHundred\,ms for 0--100 files.
Under \concTasks{}-way concurrency (\concCalls{} syscalls): p50 \concMed\,ms, p99 \concTail\,ms, contended commits p99 \concCommitTail\,ms; the fsynced begin record serializes dispatch.
Proxy egress sustains \benchProxyMiBs\,MiB/s (host \benchHostMiBs, kernel fetch \benchFetchMiBs), and each log entry costs \benchAuditBytes\,B and \benchVerifyUs\,$\mu$s to verify.

\noindent\textbf{End to end.}
On the daily suite, \sys takes a median \dailyAoosMedianSec\,s and \dailyAoosMedianCalls{} calls, against \dailyBaselineMedianSec\,s and \dailyBaselineMedianCalls{} for the baseline.

\noindent\textbf{Robustness.}
The kernel stays consistent under contention and crashes.
\stressConcN{} concurrent committers all succeeded after \stressRetries{} retries, and after \stressKillRounds{} \code{kill -9} rounds every restart verified the chain and left no orphan, in \stressRestartMs\,ms.
Crashing mid-outbox leaves exactly one delivery after restart, a visible begin-without-end, and committed files intact; before commit nothing fires, and after a compensable effect it stays uncompensated but logged.

\begin{answer}{Finding 4}
Mediation costs milliseconds per effect (\benchRttMin--\benchRttMax\,ms per syscall, \benchTaskCreate\,ms per task) and about $\dailyWallRatio\times$ end-to-end time on daily work, as typed syscalls take more model turns (median \dailyAoosMedianCalls{} vs.\ \dailyBaselineMedianCalls{} calls), not kernel time; the durable log serializes concurrent calls (p99 \concTail\,ms), which group commit would lift.
\end{answer}

\section{Related Work}
\label{sec:related}

\begin{table}[t]
\centering
\footnotesize
\setlength{\tabcolsep}{2.2pt}
\rowcolors{2}{zebra}{white}
\begin{tabular}{@{}lcccccccc@{}}
\toprule
System & Shell & Tx & Irrev. & Taint & Audit & Atten. & Formal & Paired \\
\midrule
Claude Code & \half & \half & \xmark & \xmark & \xmark & \xmark & \xmark & \na \\
Codex CLI & \half & \xmark & \xmark & \xmark & \xmark & \xmark & \xmark & \na \\
Gemini CLI & \half & \half & \xmark & \xmark & \xmark & \xmark & \xmark & \na \\
DeltaBox, Crab & \half & \cmark & \xmark & \xmark & \na & \na & \na & \na \\
CaMeL & \na & \xmark & \half & \cmark & \na & \na & \na & \half \\
IsolateGPT, Progent & \na & \xmark & \half & \na & \na & \na & \na & \half \\
AIOS, AgentKernel & \na & \xmark & \xmark & \na & \na & \na & \na & \na \\
Agent libOS & \xmark & \half & \half & \na & \half & \half & \na & \na \\
TxOS & \cmark & \cmark & \xmark & \na & \na & \na & \na & \na \\
\midrule
\textbf{\sys} & \cmark & \cmark & \cmark & \cmark & \cmark & \cmark & \cmark & \cmark \\
\bottomrule
\end{tabular}
\caption{System positioning (\cmark{} yes, \half{} partial, \xmark{} no, \na{} not addressed; CLIs follow~\cite{li2026ring0}). Shell: shells and children mediated; Tx: transactions; Irrev.: irreversible effects gated; Taint: provenance gating; Audit: tamper-evident log; Atten.: attenuated delegation; Formal: formal model; Paired: measured with and without the mechanism.}
\label{tab:positioning}
\end{table}

\noindent\textbf{Agent security architectures (Table~\ref{tab:positioning}).}
CaMeL separates control from data flow~\cite{debenedetti2026camel}, IsolateGPT isolates applications~\cite{wu2025isolategpt}, Progent applies a privilege policy to tool calls~\cite{shi2025progent}, and reachability-based confinement restricts what injected content influences~\cite{xiong2026capability}.
These systems improve what the model plans; \sys constrains what any plan can do. A recent systematization maps OS protections onto agents but builds no system~\cite{li2026ring0}.
Agent libOS, the closest substrate, offers typed capabilities, budgets, and durable work units~\cite{zhang2026agentlibos} but mediates only its own runtime; \sys also confines child processes and adds transactions, an outbox, and an audit chain.

\noindent\textbf{Transactions and protection.}
The transaction mechanism spans databases~\cite{gray1981transaction,mohan1992aries}, the kernel~\cite{porter2009txos}, and flash~\cite{prabhakaran2008txflash}, all assuming every operation is undoable; \sys adds effect classification and a commit-point gate, and its snapshot comparison measures the gap (\cref{sec:eval-snapshot}).
Sagas~\cite{garciamolina1987sagas} and the transactional outbox~\cite{richardson2018microservices} assume a trusted application; \sys applies them to an untrusted one.
The reference-monitor criteria~\cite{anderson1972computer,saltzer1975protection}, capabilities~\cite{watson2010capsicum}, and information flow~\cite{zeldovich2006making} supply \sys's vocabulary, and unlike provenance and replay~\cite{muniswamy2006pass,ma2016protracer,dunlap2002revirt}, \sys logs only mediated effects.

\section{Conclusion}
\label{sec:conclusion}

Agents act with their user's authority on attacker-writable instructions, defended at the model.
\sys runs them in ring~3 beneath a kernel that mediates every effect and defers what the world cannot undo, turning \glmBaselineDirectSucc{}/\glmBaselineDirectN{} attacks into \glmAoosDirectSucc{} at milliseconds per effect.
The price is an operator at commit time: headless, every held effect is a utility miss, and pre-approval restores utility only by readmitting the injection.
Each verification layer, from the Alloy and TLA$^{+}$ models to the fuzzer, caught a defect the others missed, so a kernel needs all of them.
The lesson is the OS's oldest: never trust the program.

\bibliographystyle{plain}
\bibliography{reference}

\end{document}